\documentclass[aps,prd,10pt,onecolumn,superscriptaddress,nofootinbib,showpacs,floatfix]{revtex4-2}

\usepackage{amsmath,amssymb,amsfonts}
\usepackage{graphicx}
\usepackage{bm}
\usepackage{xcolor}
\usepackage[colorlinks=true,linkcolor=blue,citecolor=blue,urlcolor=blue]{hyperref}
\usepackage{orcidlink}

\newcommand{\E}{\mathcal{E}}
\newcommand{\Lz}{\mathcal{L}}
\newcommand{\rI}{r_{\rm ISCO}}
\newcommand{\rmn}{r_{\rm min}}
\newcommand{\zc}{\zeta_c}

\newcommand{\XTEqUpper}{2.98}
\newcommand{\GROqUpper}{2.76}
\newcommand{\GRSqUpper}{6.77}
\newcommand{\TauMin}{42.6}
\newcommand{\TauMax}{232.6}
\newcommand{\AccMin}{0.509}
\newcommand{\AccMax}{0.611}
\newcommand{\EssMin}{27\,864}
\newcommand{\QuadError}{10^{-5}}
\newcommand{\GRSqLowerCut}{6.35}
\newcommand{\GRSqHigherCut}{6.92}
\newcommand{\GRSqRadiusCut}{6.64}
\newcommand{\GRSqSplit}{5.48}
\newcommand{\GRSqOldMass}{5.70}
\newcommand{\GRSqNarrow}{5.16}
\newcommand{\GRSqTwoRadii}{7.07}
\newcommand{\MzeroMightyTwo}{358}
\newcommand{\McriticalMightyTwo}{334}
\newcommand{\MeightMightyTwo}{245}

\hypersetup{pdftitle={Probing effective quantum gravity with quasiperiodic oscillations},pdfauthor={Sardor Murodov}}

\begin{document}

\title{Probing effective quantum gravity with quasiperiodic oscillations}

\author{Sardor Murodov\orcidlink{0000-0003-2360-4475}}
\email{s.murodov@newuu.uz}
\affiliation{New Uzbekistan University, Movarounnahr Street 1, Tashkent 100000, Uzbekistan}
\affiliation{Institute of Fundamental and Applied Research, National Research University TIIAME, Kori Niyoziy 39, Tashkent 100000, Uzbekistan}

\begin{abstract}
We investigate whether high-frequency quasiperiodic oscillations can distinguish black holes from wormholes in covariant effective quantum gravity. Our starting point is a family of static spacetimes without Cauchy horizons. The orbital and radial epicyclic frequencies vary smoothly across the transition between the black hole and wormhole branches. We use the relativistic precession model to interpret the frequency pairs observed in microquasars and an ultraluminous X-ray source. For the ultraluminous source, either branch can reproduce the observed frequencies if the mass and orbital radius are allowed to vary. Independent dynamical mass measurements provide a more stringent test in microquasars. The static model yields its tightest bounds on the quantum length scale where the inferred masses fall furthest below the dynamical estimates. At a fixed frequency ratio, stronger quantum corrections shift the emission radius outward and further reduce the mass required to match the upper peak. Moderate prograde spin resolves this discrepancy in Kerr and in phenomenological rotating extensions of the static solution. The rotating extensions allow larger quantum corrections. For the microquasars with the largest mass discrepancies, the Bayesian evidence favors Kerr under the adopted priors.
\end{abstract}

\maketitle

\section{Introduction}\label{sec:intro}

Gravitational waves from binary black-hole mergers~\cite{LIGO2016} and horizon-scale images of M87* and Sgr~A*~\cite{EHT2019,EHT2022} probe the strong gravitational field outside compact objects. A theory that resolves the central singularity may also change the exterior metric. Whether such a change is measurable depends on how rapidly the correction falls off with distance. In loop quantum gravity~\cite{Ashtekar2004,Rovelli2008}, one can study this question in effective models that incorporate quantum corrections into the Hamiltonian constraint~\cite{AOS2018}.

A central requirement in this approach is spacetime covariance. Imposing it in spherical symmetry, Zhang, Lewandowski, Ma and Yang obtained two families of black holes in effective quantum gravity (EQG)~\cite{Zhang2025PRDL}. A subsequent solution has a minimum areal radius and no Cauchy horizon~\cite{Zhang2025PRD}. As the ratio of the quantum length to the mass increases, the minimum moves from inside the event horizon to a region that an observer can reach from infinity without crossing a horizon. In the latter case it forms a wormhole throat. The absence of a Cauchy horizon removes the setting for the inner-horizon instability studied in an earlier covariant solution~\cite{Lin2025}. The dynamical stability of the new geometry remains a separate question.

The first two families have been studied through quasinormal modes and shadows~\cite{Konoplya2025}, lensing~\cite{Liu2024Lens,Wang2025Lens}, thin disks~\cite{Shu2025}, periodic orbits~\cite{Chen2025}, quasiperiodic oscillations (QPOs) and the orbit of the S2 star~\cite{Xamidov2026}. Related work has considered charged extensions~\cite{Ahmed2026QCRN,Chen2026Penrose}, particle dynamics and stellar orbits~\cite{Saidov2026,Yao2026}.

For the solution without Cauchy horizons, light rings, shadows~\cite{Liu2025PLB}, thin-disk images~\cite{Huang2026PLB} and strong lensing~\cite{Paul2026} have been studied alongside Hawking evaporation~\cite{Calza2025}, quasinormal modes~\cite{Lutfuoglu2025}, entanglement~\cite{LiuEnt2026} and the motion of spinning particles~\cite{ChenYang2025Spin}. Calculations of periodic orbits, gravitational waveforms and disk radiation~\cite{Huang2026GW} show how the correction affects massive particles. In particular, the innermost stable circular orbit (ISCO) moves outward on the black-hole branch~\cite{Huang2026PLB,ChenYang2025Spin,Huang2026GW}, reducing the binding energy available to a thin disk. Konoplya and Stashko~\cite{KonoplyaStashko2025WH} followed the transition to a wormhole using quasinormal modes, grey-body factors and Hawking radiation.

The orbital time scales of accreting stellar-mass black holes are accessible through high-frequency QPOs~\cite{Remillard2006,Belloni2012,Ingram2019}. Several sources show peaks with frequencies close to a $3{:}2$ ratio. In the relativistic precession (RP) model, the upper peak follows the orbital frequency and the lower peak follows the rate of periastron precession~\cite{Stella1998,Stella1999}. Other identifications, including those based on resonances~\cite{Abramowicz2001,Torok2005}, give different relations between a measured pair and the spacetime parameters. Any inference from the pair therefore depends on the adopted QPO model~\cite{Bambi2017,Shahzadi2024}.

This dependence matters in applications to charged black holes~\cite{Rayimbaev2022,Shaymatov2023,Rehman2026} and to solutions in scalar--tensor, higher-curvature and Kalb--Ramond theories~\cite{Rayimbaev2023,Murodov2023,Murodov2026EsGB,Jumaniyozov2024,Jumaniyozov2025}. Magnetic fields~\cite{Shaymatov2022,Qi2023,Rayimbaev2024,Murodov2026KR} and surrounding matter~\cite{AhmedNPB2026,Murodov2026Dymnikova} can also alter the frequencies. Related studies have considered rotating regular black holes~\cite{Khan2026} and the possibility of distinguishing wormholes from black holes through their exterior observables~\cite{MorrisThorne1988,Damour2007,Bambi2013WH,Deligianni2021}. For the EQG solution considered here, Sui and Wang~\cite{Sui2026} calculated the circular orbits, epicyclic frequencies, twin-peak radii and photon travel times on the black-hole branch. Their results provide a direct comparison for our calculation on that branch.

We ask whether the frequencies distinguish the two exterior branches once an independent mass measurement is imposed. At a given value of $\zeta/M$, the ratio of the two RP frequencies selects a radius and their absolute scale then fixes a mass. If this mass already falls below the dynamical estimate in the Schwarzschild limit, a correction that lowers it further can produce a tight upper bound even when the fit is poor. We quantify this effect for three microquasars and examine how much of it survives the inclusion of spin. We use Kerr as a reference and two equatorial extensions of the static metric to test the sensitivity to the rotation law. For M82 X-1 the commonly quoted mass itself depends on QPOs, so we use the frequency pair only to trace the allowed mass as a function of $\zeta/M$.

Section~\ref{sec:metric} describes the two exterior branches. In Sec.~\ref{sec:thermo} we derive the horizon mass, temperature and heat capacity. Sections~\ref{sec:dynamics} and~\ref{sec:freq} relate circular and bound orbits to the fundamental frequencies. We introduce the RP model in Sec.~\ref{sec:qpo}, present the source fits and the tests with spin in Sec.~\ref{sec:mcmc}, and discuss the implications in Sec.~\ref{sec:conclusions}. We use the signature $(-,+,+,+)$ and set $G=c=1$ unless units are restored explicitly. We also set $\hbar=k_B=1$ in the thermodynamic relations.

\section{The EQG spacetime without Cauchy horizons}\label{sec:metric}

On the asymptotically flat side of the solution of Ref.~\cite{Zhang2025PRD}, the line element in areal radius $r$ is~\cite{Liu2025PLB}
\begin{equation}
ds^2=-f(r)\,dt^2+\frac{dr^2}{\mu(r)f(r)}+r^2\left(d\theta^2+\sin^2\theta\,d\phi^2\right),
\label{eq:metric}
\end{equation}
with
\begin{equation}
f(r)=1-\frac{r^2}{\zeta^2}\arcsin\!\left(\frac{2M\zeta^2}{r^3}\right),\qquad
\mu(r)=1-\frac{4M^2\zeta^4}{r^6}.
\label{eq:fmu}
\end{equation}
Here $M$ is the mass and $\zeta\geq0$ is a length that sets the strength of the quantum correction. We write $q=\zeta/M$ and $x=r/M$. The integer $n$ in the general solution labels the branches of the inverse sine~\cite{Zhang2025PRD}. Equation~(\ref{eq:fmu}) describes $n=0$, the branch on which we calculate the orbital observables. To take the Schwarzschild limit smoothly, we define
\begin{equation}
u\equiv\frac{2M\zeta^2}{r^3},\qquad S(u)\equiv\frac{\arcsin u}{u},
\end{equation}
with $S(0)=1$. Then $f=1-2MS(u)/r$ and $\mu=1-u^2$. Setting $\zeta=0$ gives the Schwarzschild metric. For $r\gg(2M\zeta^2)^{1/3}$,
\begin{equation}
f=1-\frac{2M}{r}-\frac{4M^3\zeta^4}{3r^7}+O(r^{-13}),\qquad \mu=1-\frac{4M^2\zeta^4}{r^6},
\end{equation}
which identifies $M$ as the ADM mass. In particular, the leading correction to the lapse falls off as $r^{-7}$. Differentiation with respect to $r$ gives
\begin{equation}
f'=\frac{2M}{r^2}\left(\frac{3}{\sqrt{\mu}}-2S\right),\qquad
f''=-\frac{M}{r^3}\left(4S+\frac{18u^2}{\mu^{3/2}}\right).
\label{eq:fprime}
\end{equation}

For $\zeta>0$, the condition $u\leq1$ restricts the areal radius to $r\geq\rmn=(2M\zeta^2)^{1/3}$. As $r$ approaches $\rmn$ from above, $\mu$ vanishes and $f'$ diverges, while the lapse tends to the finite value
\begin{equation}
f(\rmn)=1-\frac{\pi}{2}\left(\frac{2M}{\zeta}\right)^{2/3}.
\end{equation}
On the $n=0$ side, introduce a local radial coordinate $\rho$ by $d\rho/dr=1/\sqrt{\mu}$ and choose $\rho=0$ at $\rmn$. Since $\mu\simeq6(r-\rmn)/\rmn$, one has $r-\rmn\simeq3\rho^2/(2\rmn)$. A smooth continuation across this minimum uses the $n=1$ branch of the inverse sine~\cite{Zhang2025PRD}. The sign of $f(\rmn)$ determines whether the minimum is accessible from the asymptotically flat exterior. The lapse increases outwards, and a unique zero $r_h\geq\rmn$ exists on the $n=0$ side when $f(\rmn)\leq0$, or
\begin{equation}
\zeta\le\zc=\frac{\pi^{3/2}}{\sqrt2}M\simeq3.937M,
\label{eq:zc}
\end{equation}
equivalently, $M\geq m_o=(\zeta/2)(2/\pi)^{3/2}$~\cite{Zhang2025PRD}. We denote the critical ratio by $q_c=\zc/M$. For $0<q<q_c$ the minimum lies inside the event horizon, with no inner Cauchy horizon. At $q=q_c$ the two surfaces coincide at $r_h=\rmn=\pi M$. For $q>q_c$ the $n=0$ region extends to a static throat. We refer to this case as the wormhole branch. Its continuation on the $n=1$ side contains a horizon and approaches a de Sitter-like region~\cite{Zhang2025PRD}.

A Planck-length value of $\zeta$ would give $q$ of order $10^{-39}$ for a $10M_\odot$ object. The exterior corrections would then be far too small to measure. As in studies of shadows and lensing~\cite{Liu2025PLB,Paul2026,Konoplya2025}, we allow $q$ to vary and ask which macroscopic values are consistent with the observations.

\begin{figure}[t]
\includegraphics[width=\textwidth]{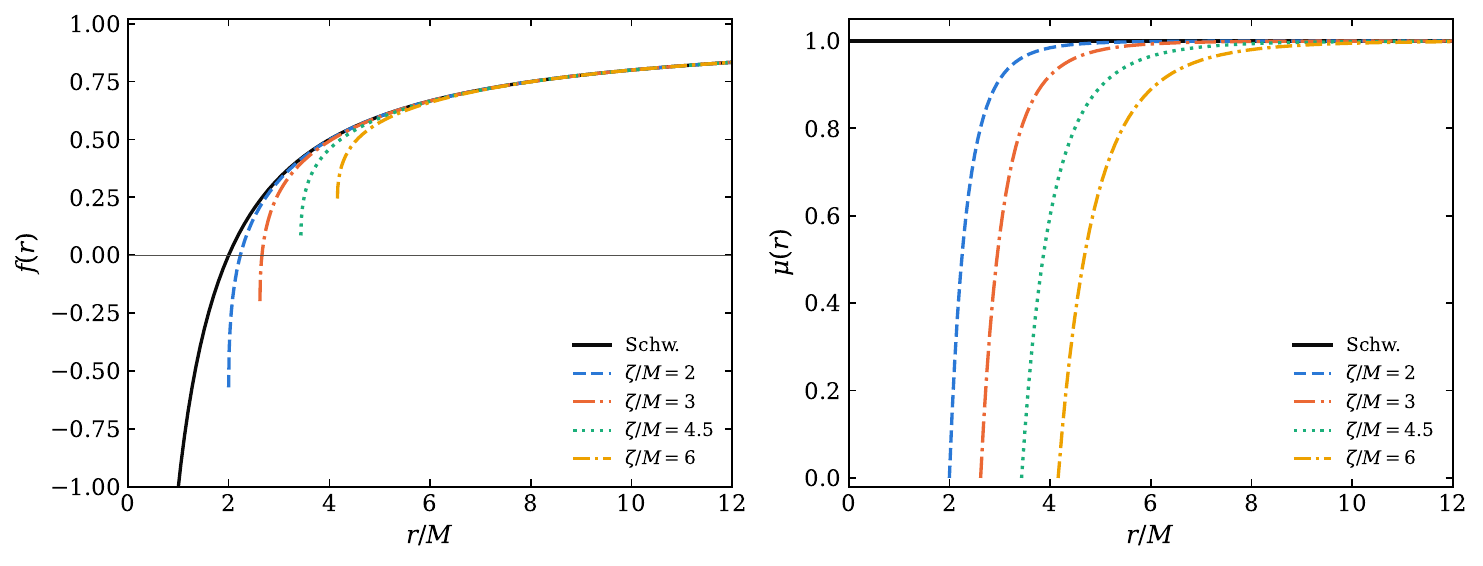}
\caption{Lapse $f$ (left) and radial factor $\mu$ (right) on the asymptotically flat side. The curves for $\zeta/M=2,3$ describe black holes and those for $4.5,6$ describe wormholes. Each EQG curve begins at $\rmn$. The black curves give the Schwarzschild limit.}
\label{fig:metric}
\end{figure}

The left panel of Fig.~\ref{fig:metric} shows how the two exteriors differ. The curves for $q=2$ and $3$ begin below zero and cross the axis at the horizon. For $q=4.5$ and $6$ the lapse is positive even at the throat. In all four cases $\mu$ rises rapidly from zero towards unity. At the ISCO the difference $1-\mu$ is at most $1.3\%$ on the black-hole branch (Table~\ref{tab:isco}).

\begin{figure}[t]
\includegraphics[width=0.62\textwidth]{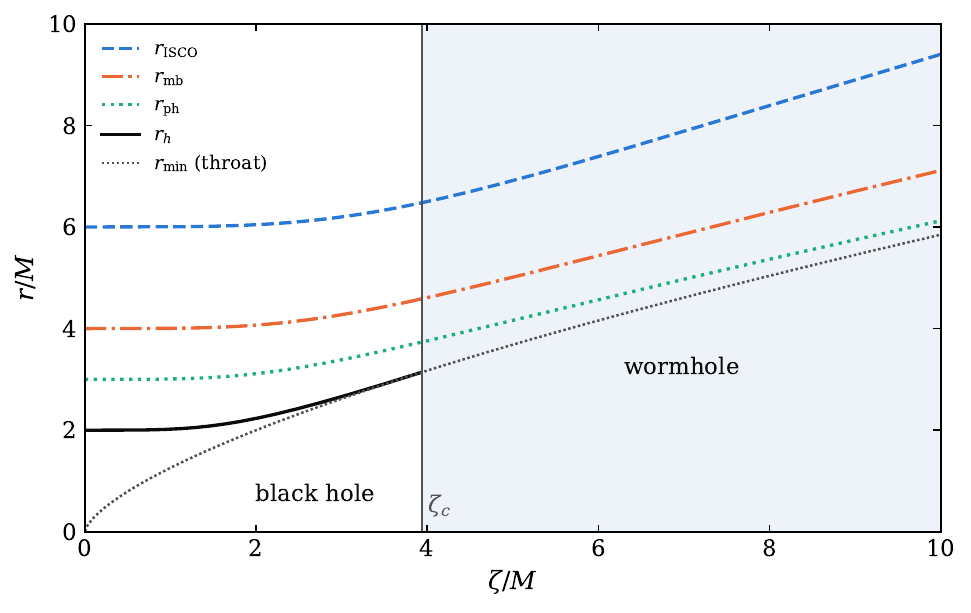}
\caption{Radii of the ISCO, marginally bound orbit $r_{\rm mb}$, photon sphere $r_{\rm ph}$, exterior horizon $r_h$ (black) and minimum areal radius $\rmn$ (dotted). The vertical line marks $q_c$. Shading denotes the wormhole branch.}
\label{fig:radii}
\end{figure}

\begin{table}[t]
\caption{Characteristic radii in units of $M$ on the $n=0$ side. BH and WH denote the black-hole and wormhole branches. A dash indicates that this exterior has no horizon. The entry $\rmn=0$ at $q=0$ is the limiting value. The horizon first coincides with the minimum at $q_c=\pi^{3/2}/\sqrt{2}$.}
\label{tab:radii}
\begin{ruledtabular}
\begin{tabular}{ccccccc}
$\zeta/M$ & $r_{\rm min}$ & $r_h$ & $r_{\rm ph}$ & $r_{\rm mb}$ & $r_{\rm ISCO}$ & branch \\
\hline
0 & 0.0000 & 2.0000 & 3.0000 & 4.0000 & 6.0000 & BH \\
1 & 1.2599 & 2.0202 & 3.0081 & 4.0045 & 6.0028 & BH \\
2 & 2.0000 & 2.2322 & 3.1117 & 4.0676 & 6.0438 & BH \\
3 & 2.6207 & 2.6609 & 3.3860 & 4.2731 & 6.1972 & BH \\
3.5 & 2.9044 & 2.9121 & 3.5656 & 4.4291 & 6.3308 & BH \\
3.9 & 3.1217 & 3.1217 & 3.7195 & 4.5718 & 6.4630 & BH \\
$q_c$ & 3.1416 & 3.1416 & 3.7342 & 4.5857 & 6.4764 & BH \\
4.5 & 3.4341 & -- & 3.9592 & 4.8052 & 6.6956 & WH \\
5 & 3.6840 & -- & 4.1626 & 5.0107 & 6.9127 & WH \\
6 & 4.1602 & -- & 4.5700 & 5.4349 & 7.3857 & WH \\
8 & 5.0397 & -- & 5.3647 & 6.2871 & 8.3911 & WH \\
\end{tabular}
\end{ruledtabular}
\end{table}

The horizon approaches the minimum so closely that the two radii already agree to four decimal places at $q=3.9$ (Table~\ref{tab:radii}). The exterior circular orbits behave differently. For $0\leq q\leq10$ we find one unstable photon sphere outside the horizon or throat, given by $2f=rf'$, in agreement with Ref.~\cite{Liu2025PLB}. Its radius increases from $3M$ to $3.73M$ between $q=0$ and $q_c$. Figure~\ref{fig:radii} shows that the photon sphere, the marginally bound orbit ($\E=1$) and the ISCO all move smoothly through the transition. The ISCO shifts by $0.48M$ up to $q_c$ and by a further $1.91M$ between $q_c$ and $q=8$.

\section{Horizon thermodynamics}\label{sec:thermo}

We consider the horizon on the asymptotically flat side. Writing $y=\zeta^2/r_h^2$, the horizon condition becomes $\arcsin(2M\zeta^2/r_h^3)=y$. Inverting it gives
\begin{equation}
M(r_h)=\frac{r_h}{2}\,\frac{\sin y}{y},\qquad 0<y\le\frac{\pi}{2},
\label{eq:Mrh}
\end{equation}
where $y=\pi/2$ corresponds to $r_h=\rmn$. With the time coordinate normalized at infinity, the surface gravity is $\kappa=\tfrac12\lim_{r\to r_h^+}\sqrt{\mu}\,f'$. At the critical point the two factors must be taken together. Using $\sqrt{\mu(r_h)}=\cos y$ and $S(u_h)=y/\sin y$ in Eq.~(\ref{eq:fprime}), we obtain
\begin{equation}
T_H=\frac{\kappa}{2\pi}=\frac{1}{4\pi r_h}\left(\frac{3\sin y}{y}-2\cos y\right).
\label{eq:TH}
\end{equation}
The Schwarzschild value $1/(4\pi r_h)$ follows as $y\to0$. At fixed $\zeta$, Eq.~(\ref{eq:Mrh}) gives $dM/dr_h=(3\sin y/y-2\cos y)/2=2\pi r_hT_H$. The first law $dM=T_H\,dS_{\rm BH}$ is therefore consistent with the Bekenstein--Hawking area law~\cite{Bekenstein1973,Hawking1975},
\begin{equation}
S_{\rm BH}=\pi r_h^2 .
\end{equation}
We set the additive function of $\zeta$ left by the integration to zero. This argument checks thermodynamic consistency along a sequence of fixed $\zeta$. Deriving the entropy from the underlying theory or varying $\zeta$ would require additional input. Along the same sequence the heat capacity is
\begin{equation}
C=\frac{\partial M/\partial r_h}{\partial T_H/\partial r_h}
=-\frac{2\pi r_h^2\,g(y)}{g(y)+2y\,g'(y)},\qquad g(y)=\frac{3\sin y}{y}-2\cos y .
\label{eq:C}
\end{equation}
The sign of $C$ follows directly from $\sin y-y\cos y=\int_0^y t\sin t\,dt\leq y^2\sin y/2$. Indeed, $y^2g'(y)=2y^2\sin y-3(\sin y-y\cos y)\geq y^2\sin y/2>0$ for $0<y\leq\pi/2$. Since $g(0)=1$ by continuity, both $g$ and $g+2yg'$ are positive. The heat capacity remains negative and finite at every finite horizon radius on this branch.

\begin{figure}[t]
\includegraphics[width=\textwidth]{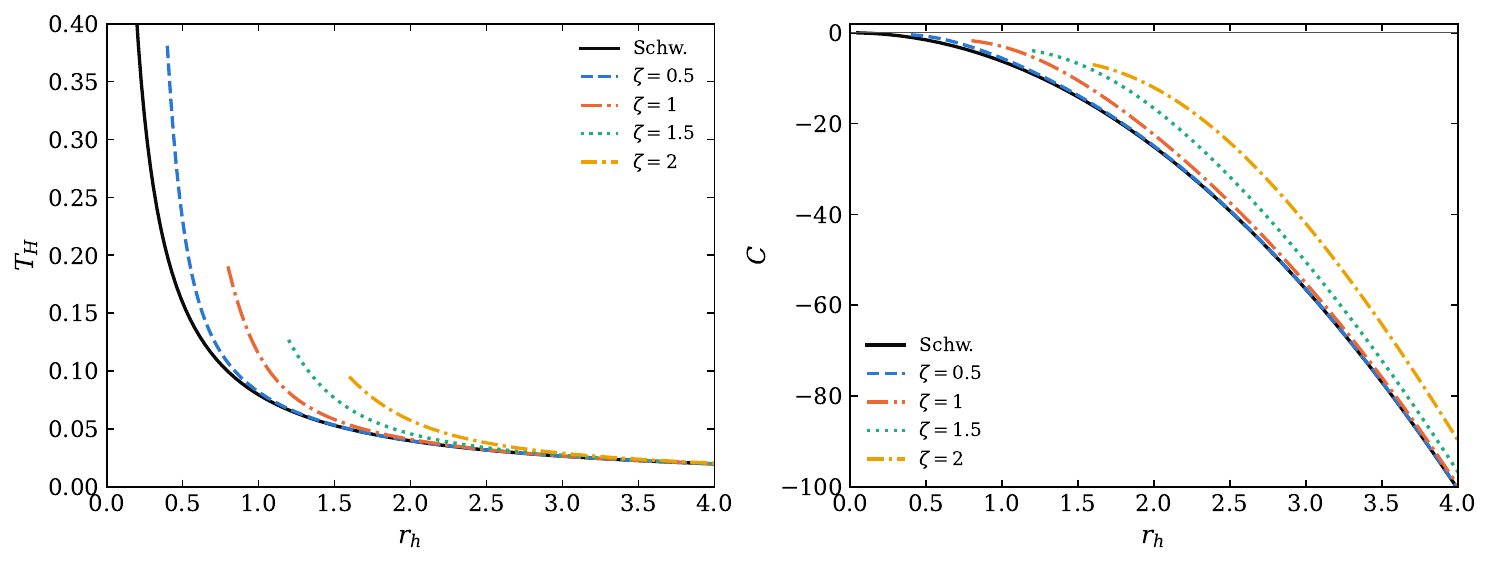}
\caption{Hawking temperature (left) and heat capacity (right) along sequences of fixed $\zeta=0.5,1,1.5,2$, with all lengths in a common unit. Each EQG curve starts at $r_h=\zeta\sqrt{2/\pi}$. The black curves show the Schwarzschild values.}
\label{fig:thermo}
\end{figure}

Figure~\ref{fig:thermo} compares solutions at the same horizon radius. The EQG black hole is hotter than its Schwarzschild counterpart and has a smaller heat capacity in absolute value. The difference grows towards $r_h=\zeta\sqrt{2/\pi}$, where $M=m_o$ and $T_H=3/(2\pi^2r_h)=3/(2\pi^3m_o)$. Thus the horizon reaches the minimum radius at a finite, nonzero temperature.

At fixed mass the comparison is slightly different. Combining Eqs.~(\ref{eq:Mrh}) and~(\ref{eq:TH}) gives $T_H/T_{\rm Schw}=8\pi MT_H=(\sin y/y)g(y)$. The ratio rises from unity to $1.252$ at $q\simeq3.085$ and falls to $12/\pi^2\simeq1.216$ at $q_c$. This reproduces the temperature maximum found numerically in Refs.~\cite{KonoplyaStashko2025WH,Calza2025}. These results describe a family of stationary solutions. Following an evaporating black hole through the transition would require a dynamical treatment.

\section{Test-particle dynamics}\label{sec:dynamics}

\subsection{Equations of motion and effective potential}

Time translation and axial symmetry give the conserved specific energy $\E=f\dot t$ and specific angular momentum $\Lz=r^2\sin^2\theta\,\dot\phi$. A dot denotes differentiation with respect to the particle's proper time $\tau$. We choose the equatorial plane, $\theta=\pi/2$, and use $g_{\mu\nu}\dot x^\mu\dot x^\nu=-1$ to write
\begin{equation}
\dot r^2=\mu(r)\left[\E^2-V_{\rm eff}(r)\right],\qquad V_{\rm eff}=f(r)\left(1+\frac{\Lz^2}{r^2}\right).
\label{eq:rdot}
\end{equation}
For $r>\rmn$, the turning points satisfy $\E^2=V_{\rm eff}$. The factor $\mu$ changes the radial speed between them. At a wormhole throat, $\dot r$ also vanishes for a particle with $\E^2>V_{\rm eff}(\rmn)$. In that case $(d\rho/d\tau)^2=\E^2-V_{\rm eff}$ remains positive. The particle passes into the $n=1$ region as the areal radius reaches its minimum and begins to increase~\cite{Zhang2025PRD}.

\begin{figure}[t]
\includegraphics[width=\textwidth]{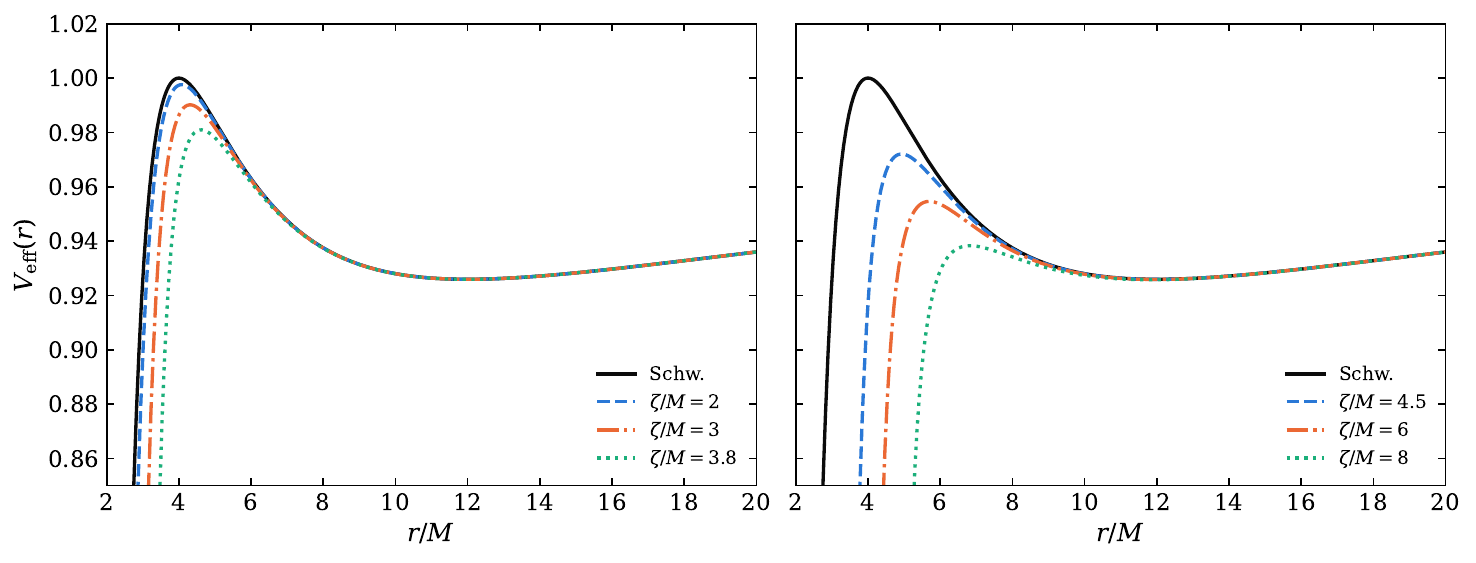}
\caption{Effective potential at $\Lz=4M$ for black holes with $\zeta/M=2,3,3.8$ (left) and wormholes with $\zeta/M=4.5,6,8$ (right). The black curve in each panel gives the Schwarzschild potential.}
\label{fig:potential}
\end{figure}

For $\Lz=4M$ the Schwarzschild potential has a maximum of unity at $r=4M$. In Fig.~\ref{fig:potential} this maximum moves out to $4.61M$ at $q=3.8$ and $6.83M$ at $q=8$, while its height falls to $0.981$ and $0.938$, respectively. The outer minimum changes much less, leaving only a shallow well at $q=8$. Beyond $10M$ all the curves shown differ from the Schwarzschild potential by less than $0.1\%$. On the wormhole branch an inward-moving particle that clears the barrier reaches the throat with finite speed in $\rho$.

\subsection{Effective radial force}

At fixed $\E$ and $\Lz$, Eq.~(\ref{eq:rdot}) gives $\ddot r=[\mu'(\E^2-V_{\rm eff})-\mu V_{\rm eff}']/2$. At an ordinary turning point the first term vanishes. We use the remaining coordinate acceleration as an effective radial force,
\begin{equation}
F(r)=-\frac{\mu}{2}\,\frac{dV_{\rm eff}}{dr}
=-\frac{\mu}{2}\left[f'\left(1+\frac{\Lz^2}{r^2}\right)-\frac{2f\Lz^2}{r^3}\right].
\label{eq:force}
\end{equation}

\begin{figure}[t]
\includegraphics[width=\textwidth]{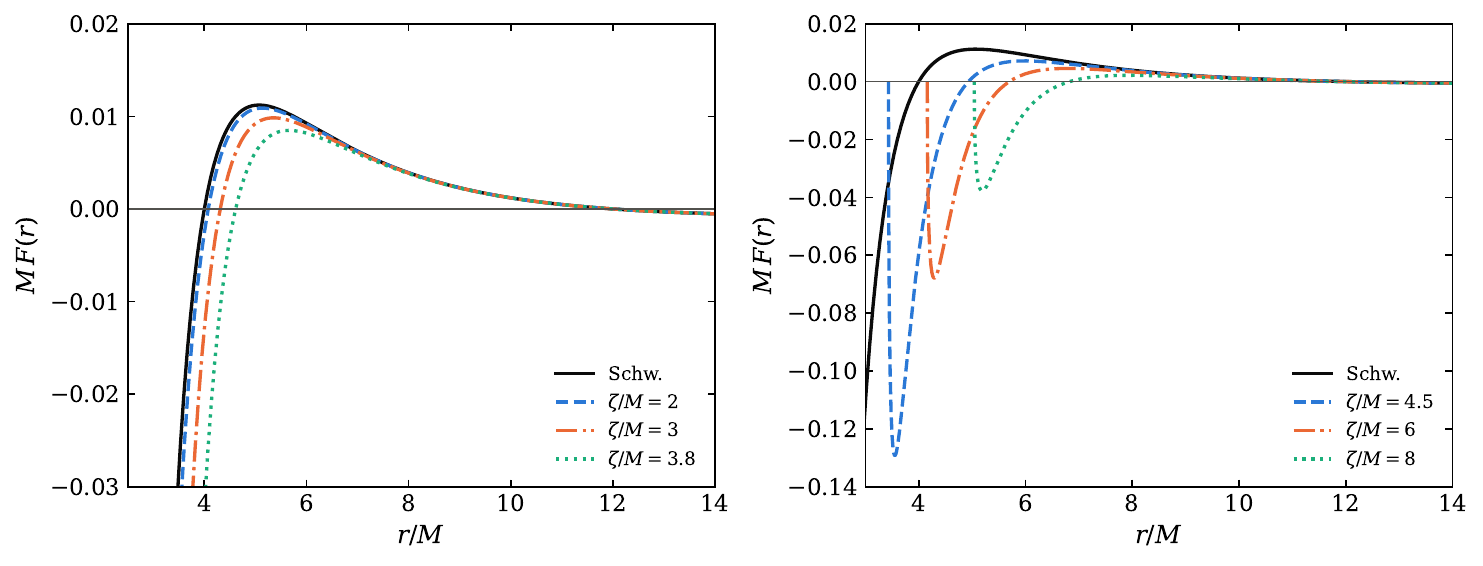}
\caption{Effective radial force at a potential turning point for the same parameters as in Fig.~\ref{fig:potential}. Positive values correspond to outward acceleration in $r$. The larger vertical range on the right resolves the minima just outside the wormhole throats.}
\label{fig:force}
\end{figure}

The zeros of $F$ away from $\rmn$ in Fig.~\ref{fig:force} correspond to the extrema of $V_{\rm eff}$. With the circular-orbit energy imposed, the inner zero gives an unstable orbit and the outer one a stable orbit. The maximum of $MF$ between them falls from $0.0112$ in Schwarzschild to $0.0085$ at $q=3.8$ and $0.0022$ at $q=8$.

The sharp minima in the right panel lie only $0.12M$--$0.15M$ outside the throat. For $q=4.5,6,8$ the respective minima of $MF$ are $-0.129$, $-0.068$ and $-0.038$. Closer to the throat, $f'$ grows as $\mu^{-1/2}$, so $F$ tends to zero as $-\sqrt{\mu}$. This zero has a different origin from the two extrema of the potential. A crossing particle retains the term $\mu'(\E^2-V_{\rm eff})/2$ in its radial acceleration. The limit of $F$ at the throat therefore gives no additional circular orbit.

\subsection{Circular orbits and the ISCO}

Circular orbits require $V_{\rm eff}=\E^2$ and $V_{\rm eff}'=0$, which give
\begin{equation}
\E^2=\frac{2f^2}{2f-rf'},\qquad \Lz^2=\frac{r^3f'}{2f-rf'} .
\label{eq:circ}
\end{equation}
For timelike circular orbits in the exterior, $2f-rf'>0$ and $r>r_{\rm ph}$. Radial stability requires $V_{\rm eff}''>0$ at fixed $\Lz$. Substitution of Eq.~(\ref{eq:circ}) into $V_{\rm eff}''=0$ yields the ISCO condition
\begin{equation}
\frac12ff''-f'^2+\frac{3ff'}{2r}=0 .
\label{eq:isco}
\end{equation}
We take the outermost root on the branch connected to stable circular orbits at large radii. The function $\mu$ is positive there, so it cannot change the sign of the restoring term in the radial equation. Section~\ref{sec:freq} shows how it nevertheless changes the oscillation frequency.

\begin{figure}[t]
\includegraphics[width=\textwidth]{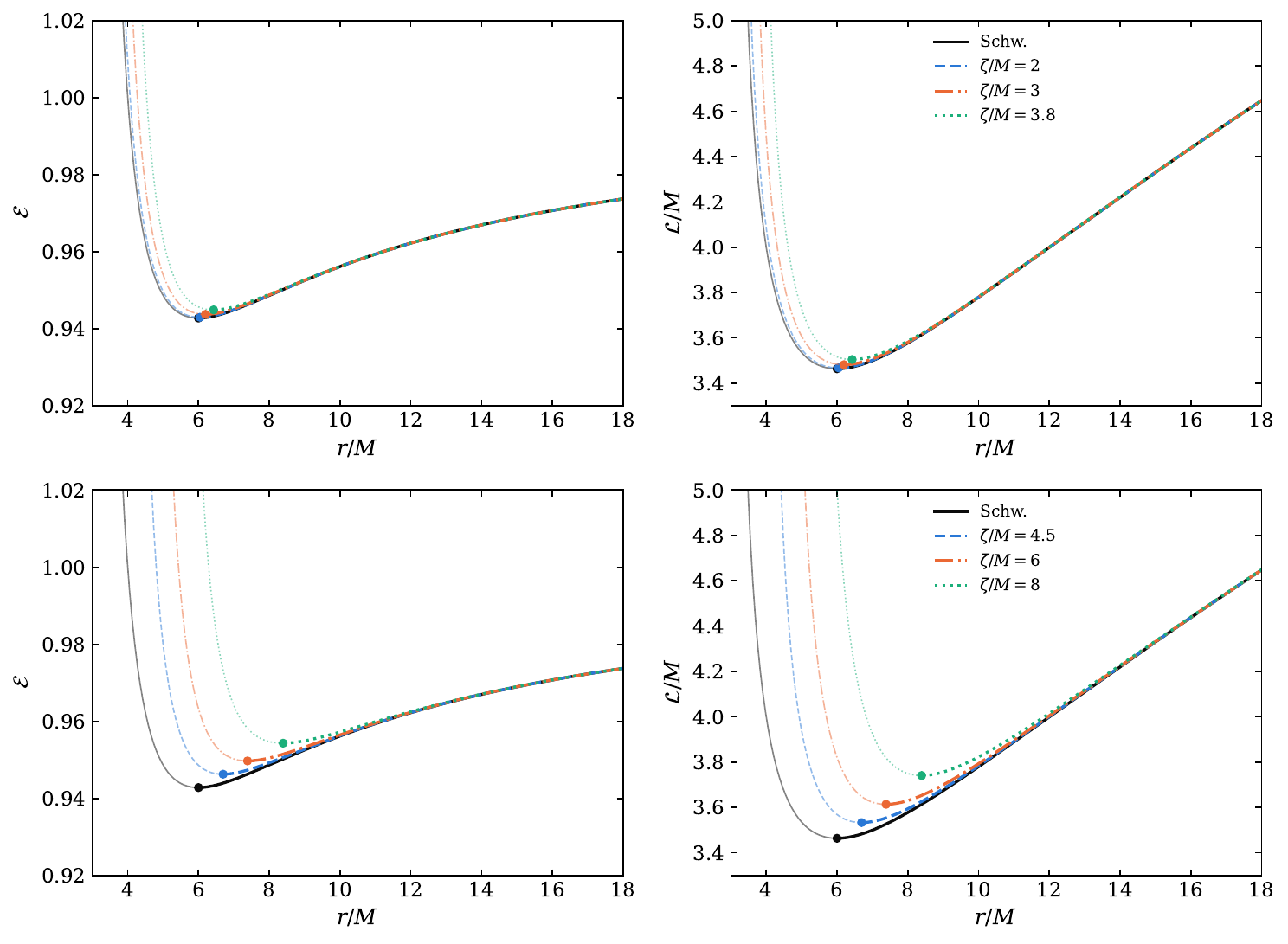}
\caption{Specific energy (left) and angular momentum (right) along timelike circular orbits. The upper row shows black holes with $\zeta/M=2,3,3.8$ and the lower row wormholes with $\zeta/M=4.5,6,8$. Thick and thin curves denote stable and unstable orbits, respectively. Dots mark the ISCO. Black curves give the Schwarzschild limit.}
\label{fig:circular}
\end{figure}

\begin{figure}[t]
\includegraphics[width=\textwidth]{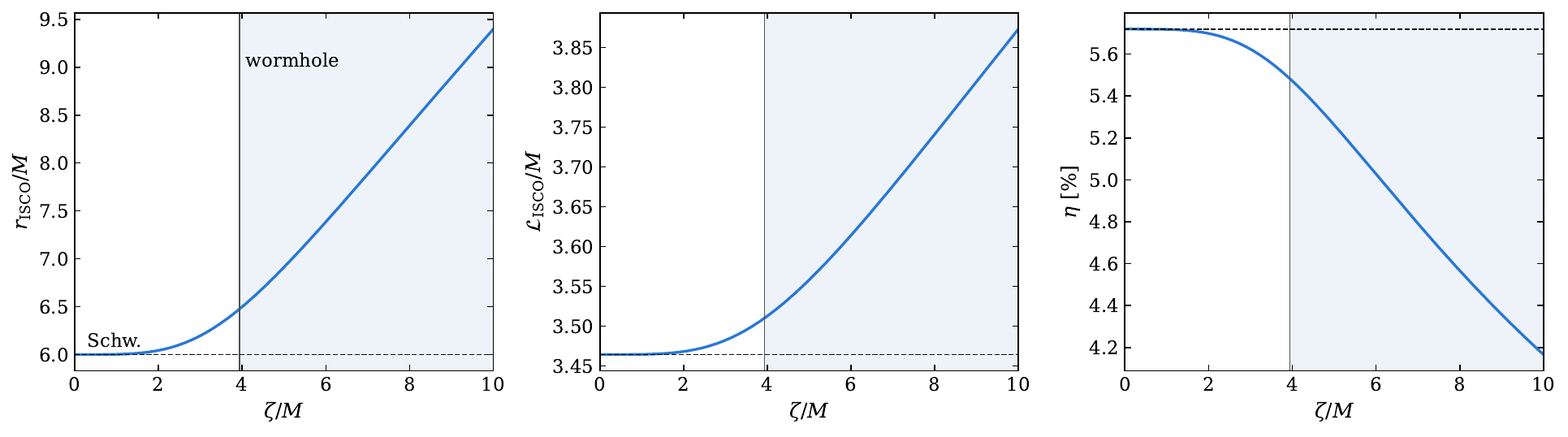}
\caption{ISCO radius (left), specific angular momentum (middle) and thin-disk efficiency $\eta=1-\E_{\rm ISCO}$ (right). Dashed lines give the Schwarzschild values. The shaded region corresponds to the wormhole branch.}
\label{fig:isco}
\end{figure}

\begin{table}[t]
\caption{Circular-orbit quantities evaluated at the ISCO, including the thin-disk efficiency $\eta=1-\E_{\rm ISCO}$ and the radial factor $\mu$. The last column gives the periastron advance per radial period for a separate bound orbit with $r_p=10M$ and $r_a=20M$.}
\label{tab:isco}
\begin{ruledtabular}
\begin{tabular}{ccccccc}
$\zeta/M$ & $r_{\rm ISCO}/M$ & $\mathcal{E}_{\rm ISCO}$ & $\mathcal{L}_{\rm ISCO}/M$ & $\eta$ [\%] & $\mu(r_{\rm ISCO})$ & $\Delta\phi$ [deg] \\
\hline
0 & 6.0000 & 0.9428 & 3.4641 & 5.719 & 1.0000 & 126.18 \\
1 & 6.0028 & 0.9428 & 3.4643 & 5.718 & 0.9999 & 126.18 \\
2 & 6.0438 & 0.9430 & 3.4680 & 5.698 & 0.9987 & 126.23 \\
3 & 6.1972 & 0.9438 & 3.4822 & 5.623 & 0.9943 & 126.43 \\
3.5 & 6.3308 & 0.9444 & 3.4952 & 5.557 & 0.9907 & 126.64 \\
3.9 & 6.4630 & 0.9451 & 3.5087 & 5.490 & 0.9873 & 126.89 \\
$q_c$ & 6.4764 & 0.9452 & 3.5101 & 5.483 & 0.9870 & 126.92 \\
4.5 & 6.6956 & 0.9463 & 3.5336 & 5.372 & 0.9818 & 127.45 \\
5 & 6.9127 & 0.9474 & 3.5579 & 5.262 & 0.9771 & 128.12 \\
6 & 7.3857 & 0.9497 & 3.6139 & 5.027 & 0.9681 & 130.24 \\
8 & 8.3911 & 0.9543 & 3.7409 & 4.567 & 0.9531 & 139.43 \\
\end{tabular}
\end{ruledtabular}
\end{table}

The minima of $\E$ and $\Lz$ in Fig.~\ref{fig:circular} locate the same ISCO. Both move to larger radii with increasing $q$. On the black-hole branch, the change in specific energy is small, from $0.9428$ in Schwarzschild to $0.9452$ at $q_c$. By $q=8$ the ISCO has moved out to $8.39M$, with $\E_{\rm ISCO}=0.9543$ and $\Lz_{\rm ISCO}=3.74M$.

Figure~\ref{fig:isco} and Table~\ref{tab:isco} show how the outward shift affects the binding energy. Up to $q=2$, $\rI$ remains within $0.05M$ of its Schwarzschild value. It reaches $6.48M$ at $q_c$ and $9.40M$ at $q=10$. For a thin disk with zero torque at the ISCO, the efficiency $\eta=1-\E_{\rm ISCO}$ falls from $5.72\%$ at $q=0$ to $5.48\%$ at $q_c$ and $4.57\%$ at $q=8$. This estimate applies to a disk ending at the ISCO. A flow continuing through a throat would require its own inner boundary conditions. The black-hole results agree with earlier orbital calculations~\cite{Huang2026PLB,ChenYang2025Spin,Huang2026GW,Sui2026}, including the efficiency of $5.49\%$ at $q=3.9$ reported in Ref.~\cite{Huang2026GW}.

\subsection{Particle trajectories}

To compare bound orbits with the same radial range we fix the periastron at $r_p=10M$ and the apastron at $r_a=20M$. For each $q$ we obtain $\E$ and $\Lz$ from $V_{\rm eff}(r_p)=V_{\rm eff}(r_a)=\E^2$ and integrate the full radial equation together with $\dot\phi=\Lz/r^2$. The advance of the periastron in one radial period is
\begin{equation}
\Delta\phi=2\int_{r_p}^{r_a}\frac{\Lz\,dr}{r^2\sqrt{\mu\,(\E^2-V_{\rm eff})}}-2\pi .
\label{eq:prec}
\end{equation}
At fixed $f$ and turning points, the factor $\mu^{-1/2}$ increases the azimuth swept out between periastron and apastron. Changing $q$ also changes $f$ and hence the energy and angular momentum required to reach the same turning points.

\begin{figure}[t]
\includegraphics[width=0.82\textwidth]{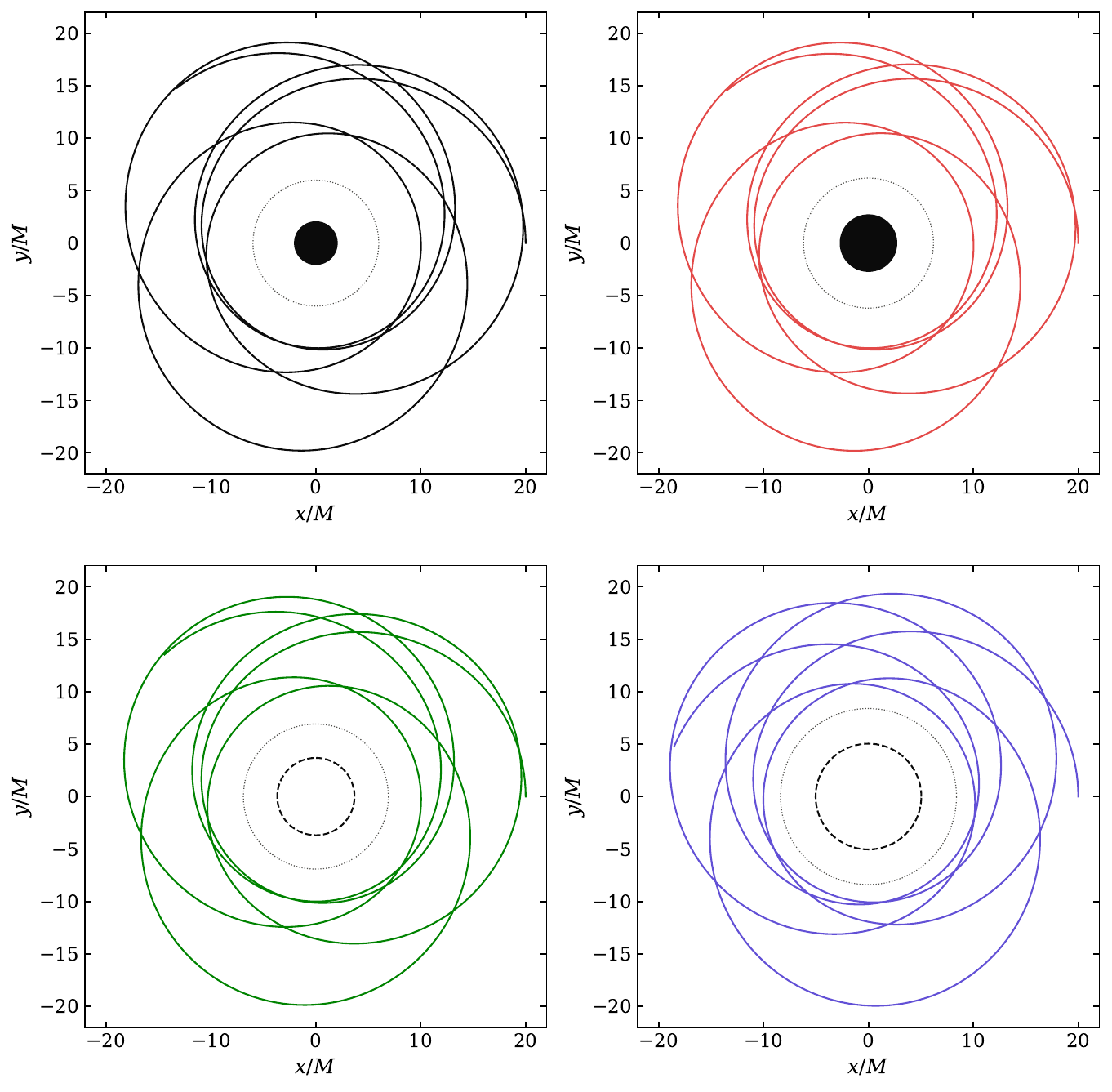}
\caption{Bound geodesics over approximately four radial periods, with $r_p=10M$ and $r_a=20M$. The upper row shows Schwarzschild (left) and an EQG black hole with $q=3$ (right). The lower row shows wormholes with $q=5$ (left) and $q=8$ (right). The filled disk marks the horizon, the dashed circle the throat and the dotted circle the ISCO.}
\label{fig:traj}
\end{figure}

The four trajectories in Fig.~\ref{fig:traj} remain outside the ISCO. Their different precession rates are easiest to see by comparing successive periastra. The advance per radial period is $126.2^\circ$ in Schwarzschild and $126.4^\circ$, $128.1^\circ$ and $139.4^\circ$ for $q=3,5,8$, respectively (Table~\ref{tab:isco}). After ten radial periods the periastron at $q=8$ is therefore about $133^\circ$ ahead of the Schwarzschild one.

\section{Fundamental frequencies}\label{sec:freq}

Let $r=r_0+\delta r$ and $\theta=\pi/2+\delta\theta$ near a circular geodesic. Linearizing the radial and polar equations in proper time gives $\omega_r^2=\mu V_{\rm eff}''/2$ and $\omega_\theta^2=\Lz^2/r_0^4$, with all coefficients evaluated at $r_0$. The terms containing derivatives of $\mu$ vanish because $\E^2-V_{\rm eff}=V_{\rm eff}'=0$ on the circular orbit. Converting to coordinate time with $dt/d\tau=\E/f$ and using Eq.~(\ref{eq:circ}) gives
\begin{align}
\Omega_\phi^2&=\Omega_\theta^2=\frac{f'}{2r},\label{eq:omphi}\\
\Omega_r^2&=\mu(r)\left[\frac12ff''-f'^2+\frac{3ff'}{2r}\right].
\label{eq:omr}
\end{align}
Spherical symmetry gives $\Omega_\theta=\Omega_\phi$, so there is no nodal precession. For Schwarzschild, Eq.~(\ref{eq:omr}) reduces to $\Omega_r^2=\Omega_\phi^2(1-6M/r)$. On the black-hole branch these results agree with Ref.~\cite{Sui2026} once the radial convention is taken into account. Their radial function is $\mu_{\rm SW}=1/\mu$ in our notation.

The bracket in Eq.~(\ref{eq:omr}) is the \emph{squared} radial frequency for the same lapse with $g_{rr}=1/f$. Restoring the EQG radial factor multiplies $\Omega_r$ by $\sqrt{\mu}$ on stable orbits. It leaves the exterior zero at the ISCO unchanged. Restoring $G$ and $c$, the frequencies in cycles per second as measured at infinity are
\begin{equation}
\nu_i=\frac{c^3}{2\pi GM}\,(M\Omega_i)=32.31\,{\rm kHz}\left(\frac{M_\odot}{M}\right)(M\Omega_i),\qquad i=r,\theta,\phi .
\label{eq:hz}
\end{equation}
As a check, we evaluated the second radial derivative of $\mu(\E^2-V_{\rm eff})$ numerically at fixed $\E$ and $\Lz$ and converted the result to coordinate time. The resulting radial frequencies agree with Eq.~(\ref{eq:omr}) to better than $10^{-5}$ in relative terms at $r/M=10,12,14$ for $q=0,2,3.8,q_c,4.5,6,8,10$.

\begin{figure}[t]
\includegraphics[width=\textwidth]{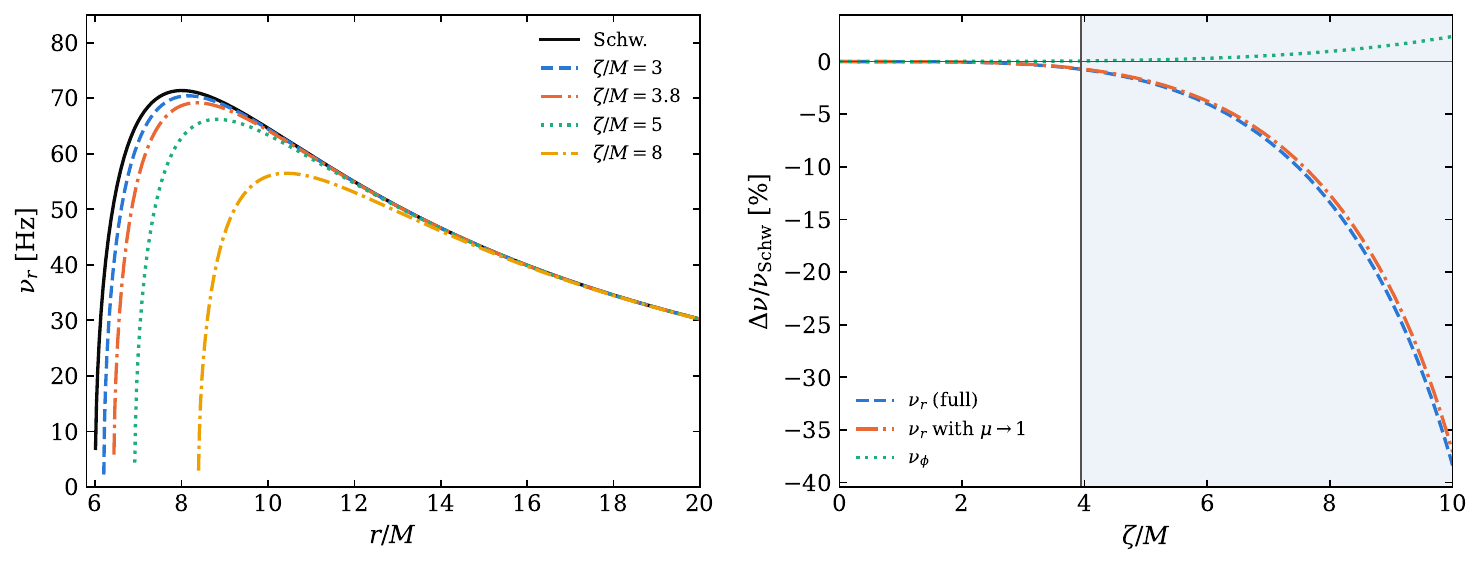}
\caption{Radial epicyclic frequency for $M=10M_\odot$ (left) and fractional frequency shifts relative to Schwarzschild at $r=10M$ (right). The two radial curves on the right use the same lapse, with either the full radial factor or $\mu=1$. The third curve gives the orbital frequency shift. Shading marks the wormhole branch.}
\label{fig:freq}
\end{figure}

In the left panel of Fig.~\ref{fig:freq}, $\nu_r$ rises from zero at the ISCO, reaches a maximum and approaches the Keplerian $r^{-3/2}$ law at large radii. For $M=10M_\odot$ the maximum falls from $71.4$\,Hz in Schwarzschild to $69.2$\,Hz at $q=3.8$ and $56.5$\,Hz at $q=8$.

The right panel compares frequencies at the same radius, $r=10M$. At $q_c$, $\nu_\phi$ rises by only $0.06\%$ while $\nu_r$ falls by $0.73\%$. At $q=8$ the corresponding shifts are about $+1\%$ and $-13.4\%$. The separation between the two radial curves measures the contribution of $\sqrt{\mu}$ at fixed lapse. It accounts for $6.6\%$ of the total radial shift at $q_c$ and $5.4\%$ at $q=8$. Most of the change in the periastron-precession frequency at this radius therefore comes from the effect of $f$ on $\nu_r$.

\section{QPOs in the relativistic precession model}\label{sec:qpo}

In the geodesic RP model~\cite{Stella1998,Stella1999}, a slightly eccentric orbit produces an upper peak at the orbital frequency and a lower peak at the periastron-precession frequency. For a common emission radius $r$ the identification is
\begin{equation}
\nu_U=\nu_\phi,\qquad \nu_L=\nu_\phi-\nu_r .
\label{eq:rp}
\end{equation}
At fixed $q$, the observed ratio fixes $\nu_r/\nu_\phi=1-\nu_L/\nu_U$ and hence the dimensionless radius on the stable branch considered here. Either peak then sets the mass through Eq.~(\ref{eq:hz}). In particular, a $3{:}2$ pair requires $\nu_r/\nu_\phi=1/3$. These commensurabilities follow from the frequency identification alone. Their occurrence does not establish a resonance or explain how the oscillations are excited.

The observational basis for assigning a common radius varies among sources. In GRO J1655--40, Strohmayer~\cite{Strohmayer2001GRO} detected the peaks near $300$ and $450$\,Hz together. We use the simultaneous $298$ and $441$\,Hz measurements of Motta et al.~\cite{Motta2014}. In XTE J1550--564 the characteristic frequencies of $184$ and $276$\,Hz come from grouped observations~\cite{Remillard2002,Stefanov2014}. Miller et al.~\cite{Miller2001} also found tentative evidence for a peak near $188$\,Hz accompanying the upper peak.

The distinction is particularly important for GRS 1915+105. The original report associated features near $113$ and $165$\,Hz with different variability classes~\cite{Remillard2003HEAD}. Belloni et al.~\cite{Belloni2006} found a broad feature near $170$\,Hz without confirming a second peak above $30$\,Hz. The simultaneous $40$ and $67$\,Hz peaks reported in Ref.~\cite{Strohmayer2001} form a different pair. We use the nominal $113$ and $168$\,Hz values tabulated in Ref.~\cite{Stefanov2014} as a conditional example and relax the common-radius assumption in Sec.~\ref{sec:mcmc}.

\begin{table}[t]
\caption{Emission radii in units of $M$ for three ratios of $\nu_U$ to $\nu_L$ in the static RP model. The last two columns give the frequencies of the $3{:}2$ pair for $M=10M_\odot$.}
\label{tab:resonance}
\begin{ruledtabular}
\begin{tabular}{cccccc}
$\zeta/M$ & $r_{3:2}$ & $r_{4:3}$ & $r_{5:4}$ & $\nu_U^{3:2}$ [Hz] & $\nu_L^{3:2}$ [Hz] \\
\hline
0 & 6.7500 & 6.4000 & 6.2500 & 184.2 & 122.8 \\
1 & 6.7519 & 6.4022 & 6.2524 & 184.2 & 122.8 \\
2 & 6.7791 & 6.4351 & 6.2881 & 183.1 & 122.1 \\
3 & 6.8868 & 6.5620 & 6.4243 & 179.1 & 119.4 \\
3.5 & 6.9868 & 6.6767 & 6.5458 & 175.5 & 117.0 \\
3.9 & 7.0906 & 6.7933 & 6.6682 & 171.9 & 114.6 \\
$q_c$ & 7.1013 & 6.8052 & 6.6807 & 171.5 & 114.3 \\
4.5 & 7.2823 & 7.0039 & 6.8870 & 165.5 & 110.3 \\
5 & 7.4696 & 7.2054 & 7.0945 & 159.6 & 106.4 \\
6 & 7.8966 & 7.6547 & 7.5530 & 147.4 & 98.3 \\
8 & 8.8526 & 8.6356 & 8.5435 & 125.1 & 83.4 \\
\end{tabular}
\end{ruledtabular}
\end{table}

Table~\ref{tab:resonance} shows that the three commensurate radii follow the ISCO outwards. For example, the $3{:}2$ radius moves from $6.75M$ in Schwarzschild to $7.10M$ at $q_c$ and $8.85M$ at $q=8$. For a $10M_\odot$ object, the corresponding upper frequency falls from $184.2$ to $171.5$ and then $125.1$\,Hz. Conversely, to keep an observed $3{:}2$ pair fixed, the mass must be about $7\%$ smaller at $q_c$ and $32\%$ smaller at $q=8$ than in Schwarzschild.

This trend has a direct consequence for the source fits. In Schwarzschild the central frequencies in Table~\ref{tab:data} imply masses of about $6.7M_\odot$, $4.2M_\odot$ and $11M_\odot$ for XTE J1550--564, GRO J1655--40 and GRS 1915+105, respectively. The first two estimates already fall below the dynamical masses. Increasing $q$ widens the gap, whereas prograde rotation can reduce it~\cite{Motta2014}.

\section{Conditional inference from twin-peak QPOs}\label{sec:mcmc}

\subsection{Data and normalized priors}

We fit each microquasar separately. Table~\ref{tab:data} distinguishes the timing measurements from the external mass estimates. We treat the quoted frequency errors as independent Gaussian standard deviations because the adopted inputs do not specify a joint covariance. This approximation does not account for uncertainties in identifying the peaks. For GRO J1655--40 the quoted mass uncertainty includes substantial systematic contributions~\cite{Beer2002}, so the Gaussian width is an approximate measure of the mass uncertainty.

For GRS 1915+105 the revised distance and inclination imply a mass of $11.2M_\odot$~\cite{Reid2023}. The revised estimate has no quoted mass error. We adopt a Gaussian width of $1.9M_\odot$, the mean of the lower and upper uncertainties in the earlier estimate of $12.4^{+2.0}_{-1.8}M_\odot$~\cite{Reid2014}, and examine the sensitivity to this choice below.

The estimate of $415\pm63M_\odot$ for M82 X-1 relies on an RP interpretation of the QPOs~\cite{Pasham2014}. The choice of the low-frequency signal to associate with the two high-frequency peaks adds uncertainty to such estimates~\cite{StuchlikKolos2015}. Using this mass as an external prior would count the high-frequency measurements twice. We therefore treat M82 X-1 separately in Sec.~\ref{sec:m82}.

\begin{table}[t]
\caption{Adopted QPO frequencies and mass priors. References beside the source names give the timing inputs. Those in the last column give the mass estimates. For GRS 1915+105 the two peaks come from different observations and the width of the mass prior is adopted from the earlier estimate.}
\label{tab:data}
\begin{ruledtabular}
\begin{tabular}{lccccc}
Source & $\nu_U$ [Hz] & $\Delta\nu_U$ [Hz] & $\nu_L$ [Hz] & $\Delta\nu_L$ [Hz] & $M/M_\odot$\\
\hline
XTE J1550--564~\cite{Remillard2002,Stefanov2014} & 276 & 3 & 184 & 5 & $9.1\pm0.61$~\cite{Orosz2011}\\
GRO J1655--40~\cite{Motta2014} & 441 & 2 & 298 & 4 & $5.4\pm0.3$~\cite{Beer2002}\\
GRS 1915+105~\cite{Remillard2006,Stefanov2014} & 168 & 3 & 113 & 5 & $11.2\pm1.9$~\cite{Reid2023,Reid2014}\\
M82 X-1~\cite{Pasham2014} & 5.07 & 0.06 & 3.32 & 0.06 & ---\\
\end{tabular}
\end{ruledtabular}
\end{table}

In the static model the parameters are $\bm\theta=(m,q,x)$, with $m=M/M_\odot$, $q=\zeta/M$ and $x=r/M$. For the timing data $\mathcal{D}$ of each source, the posterior is
\begin{equation}
p(\bm\theta\mid\mathcal{D})\propto\mathcal{L}_{\rm QPO}(\bm\theta)\,p_M(m)\,p(q)\,p(x\mid q),
\qquad
-2\ln\mathcal{L}_{\rm QPO}=\sum_{i=U,L}\left(\frac{\nu_i^{\rm th}-\nu_i^{\rm obs}}{\Delta\nu_i}\right)^2+\mathrm{const.}
\label{eq:post}
\end{equation}
We normalize the Gaussian mass prior $p_M$ over $m>0$. For the other parameters we take
\begin{equation}
p(q)=\frac{1}{10}\,\mathbf{1}_{[0,10]}(q),\qquad
p(x\mid q)=\frac{\mathbf{1}_{(x_{\rm ISCO}(q),15]}(x)}{15-x_{\rm ISCO}(q)},
\label{eq:normalized_prior}
\end{equation}
where $\mathbf{1}$ is the indicator function. The width of the allowed radial interval decreases as $q$ increases. Dividing by this width at each $q$ ensures that the prior on $q$ remains uniform after integration over the stable radii. Table~\ref{tab:priors} summarizes the static priors.

\begin{table}[t]
\caption{Baseline priors for the static RP model. Each source has its own mass prior.}
\label{tab:priors}
\begin{ruledtabular}
\begin{tabular}{lll}
Parameter & Prior & Purpose\\
\hline
$m$ & Gaussian on $m>0$, Table~\ref{tab:data} & independent dynamical mass\\
$q$ & uniform on $[0,10]$ & covers both exterior branches\\
$x\mid q$ & uniform on $(x_{\rm ISCO}(q),15]$ & stable circular geodesics\\
\end{tabular}
\end{ruledtabular}
\end{table}

With these priors the probability assigned to the black-hole branch before using the QPOs is $P_0=q_c/10=0.39374$. We report the posterior probability and the change in the odds,
\begin{equation}
P_{\rm BH}=P(q\leq q_c\mid\mathcal{D}),\qquad
\mathcal{B}=\frac{P_{\rm BH}/(1-P_{\rm BH})}{P_0/(1-P_0)}.
\label{eq:branch_odds}
\end{equation}
The odds ratio $\mathcal{B}$ compares two regions of the same static model. A large value can occur even when the model fits the source poorly. We examine the joint fit to the frequencies and the mass separately below.

\subsection{Numerical procedure and posterior checks}

For each source we sample the static posterior with four independent ensembles of 48 walkers using \texttt{emcee}~\cite{emcee}. We start the ensembles near $q=0.45$, $1.8$, $3.8$ and $6.5$ and interpolate $x_{\rm ISCO}$ on a grid with $\Delta q=0.005$. We discard the first $15\,000$ steps of each run. After $60\,000$ steps, the rank-normalized split $\widehat R$ for the ensemble mean of $x$ in GRS 1915+105 was $1.0123$. We therefore extended all four runs for this source to $150\,000$ steps.

We compare the four ensembles using both the mean over walkers at each step and individual trajectories matched by walker index across runs. The largest rank-normalized or folded split $\widehat R$~\cite{Vehtari2021} is below $1.0038$. On the unthinned chains after burn-in, mean acceptance fractions range from $\AccMin$ to $\AccMax$ and integrated autocorrelation times $\tau$ from $\TauMin$ to $\TauMax$ steps. Each run retains $T>580\tau$ steps per walker. The smallest nominal effective sample size $48T/\tau$ for a single parameter in one run is about $\EssMin$, for $x$ in GRS 1915+105. Keeping every twentieth step for the posterior summaries gives $432\,000$ draws each for XTE J1550--564 and GRO J1655--40 and $1\,296\,000$ for GRS 1915+105.

For XTE J1550--564 and GRO J1655--40, only a small fraction of the posterior lies above $q_c$. To resolve this tail we also marginalize the likelihood by direct quadrature. At fixed $(q,x)$ both frequencies are linear in $t=1/m$. The likelihood is therefore Gaussian in $t$, and Gauss--Hermite quadrature accounts for the mass prior and the Jacobian $|dm/dt|=t^{-2}$. For the radius we set $x=x_{\rm ISCO}+(15-x_{\rm ISCO})y^2$, with $0<y<1$. The normalized radial measure becomes $2y\,dy$, placing more integration points near the ISCO.

The static quadrature uses 3200 midpoints in $q$, 2200 in $y$ and 32 Gauss--Hermite nodes. We solve for $x_{\rm ISCO}$ at each $q$. Compared with a grid of 1600 and 1200 midpoints and 20 mass nodes, all three 95th percentiles of $q$ change by less than $\QuadError$. The sampled and integrated values of $q_{95}$ differ by less than $0.019$ for every source. We obtain dimensional limits from the joint distribution of $\zeta=1.4766\,mq$ in km, retaining the correlation between $m$ and $q$.

\begin{table}[t]
\caption{Static RP posteriors for the priors in Table~\ref{tab:priors}. The first three numerical columns give the Markov chain Monte Carlo (MCMC) medians and equal-tailed 68\% intervals. Quadrature gives the 95th percentiles $q_{95}$ and $\zeta_{95}$, the black-hole probability $P_{\rm BH}$ and the odds update $\mathcal{B}$ of Eq.~(\ref{eq:branch_odds}).}
\label{tab:mcmc}
\begin{ruledtabular}
\begin{tabular}{lccccccc}
Source & $M/M_\odot$ & $\zeta/M$ & $r/M$ & $q_{95}$ & $\zeta_{95}$ [km] & $P_{\rm BH}$ & $\mathcal{B}$ \\
\hline
XTE J1550--564 & $6.83^{+0.18}_{-0.19}$ & $1.28^{+1.06}_{-0.87}$ & $6.68^{+0.10}_{-0.09}$ & 2.98 & 29 & 0.9963 & 410 \\
GRO J1655--40 & $4.24^{+0.06}_{-0.06}$ & $1.18^{+0.99}_{-0.81}$ & $6.69^{+0.06}_{-0.05}$ & 2.76 & 17 & 0.9990 & 1500 \\
GRS 1915+105 & $10.60^{+0.64}_{-1.14}$ & $2.66^{+2.38}_{-1.82}$ & $6.90^{+0.59}_{-0.23}$ & 6.77 & 83 & 0.7078 & 3.7 \\
\end{tabular}
\end{ruledtabular}
\end{table}

\begin{figure}[p]
\includegraphics[width=0.49\textwidth]{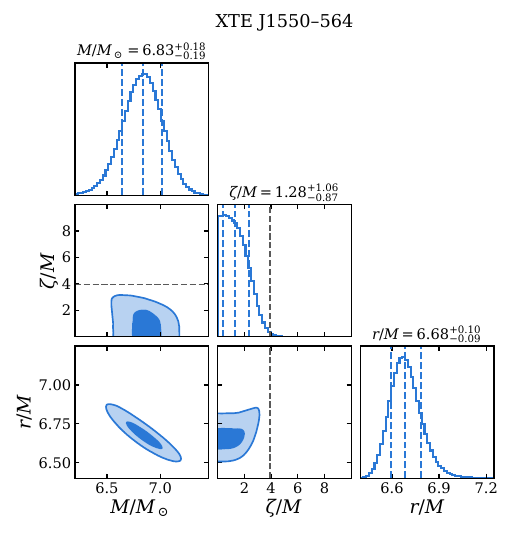}\hfill
\includegraphics[width=0.49\textwidth]{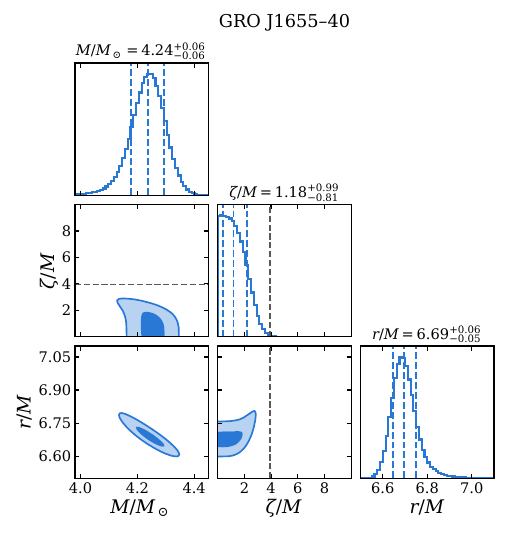}\\[5pt]
\includegraphics[width=0.49\textwidth]{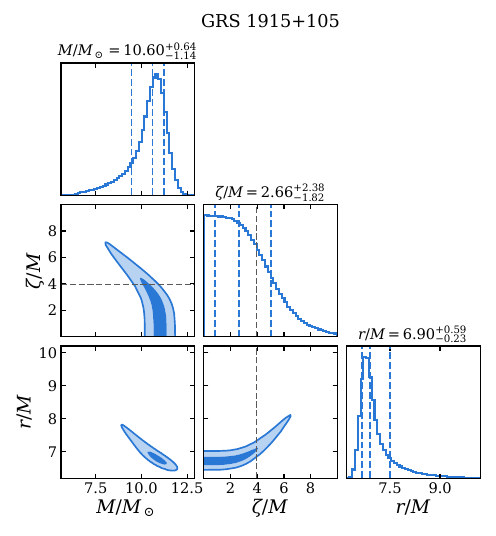}
\caption{Static RP posteriors from the pooled samples for XTE J1550--564 (upper left), GRO J1655--40 (upper right) and GRS 1915+105 (lower panel). Contours enclose 39\% and 86\% probability, corresponding to the one- and two-standard-deviation ellipses of a bivariate Gaussian. Dashed lines on the diagonal mark the 16th, 50th and 84th percentiles. Grey dashed lines indicate $q_c$.}
\label{fig:corner}
\end{figure}

The one-dimensional distributions in Fig.~\ref{fig:corner} are nearly flat at small $q$. They give upper limits, with no evidence for a nonzero lower bound. Table~\ref{tab:mcmc} gives $q_{95}=\XTEqUpper$, $\GROqUpper$ and $\GRSqUpper$ for XTE J1550--564, GRO J1655--40 and GRS 1915+105, respectively. The anticorrelation between $m$ and $x$ reflects the orbital-frequency scaling. At larger $q$ the observed ratio moves the emission radius outwards and the absolute frequency then requires a smaller mass.

The probabilities in Table~\ref{tab:mcmc} depend on the prior measure. A constant joint density in $(q,x)$ over the stable domain, for example, assigns more weight to small $q$ and raises $P_0$ from $0.39374$ to $0.44804$. For the broader posterior of GRS 1915+105 we also vary the endpoints of the normalized priors. Setting the upper limit on $q$ to 8 or 12 gives $q_{95}=\GRSqLowerCut$ or $\GRSqHigherCut$, respectively. Increasing the radial cutoff from 15 to 20 at fixed $q_{\max}=10$ gives $q_{95}=\GRSqRadiusCut$.

The assumed mass has a larger effect. Centering the prior on the earlier estimate of $12.4M_\odot$ gives $q_{95}=\GRSqOldMass$ for a symmetric width of $1.9M_\odot$ and $\GRSqSplit$ for a split normal with lower and upper widths of $1.8M_\odot$ and $2.0M_\odot$. Keeping the revised mass of $11.2M_\odot$ but adopting a narrower width of $1.2M_\odot$ gives $q_{95}=\GRSqNarrow$. This last choice illustrates the impact of a smaller inclination uncertainty through $|\delta M|/M\simeq3\cot i\,|\delta i|$, with $i$ in radians.

Finally, we allow the two GRS 1915+105 peaks to arise at separate radii. We assign each radius the prior in Eq.~(\ref{eq:normalized_prior}) and keep $m$ and $q$ common to both observations. The upper limit changes from $\GRSqUpper$ to $\GRSqTwoRadii$. Much of the restriction thus comes from fitting the upper frequency at a stable radius within the mass prior. This test leaves the physical identification of the two peaks open.

\subsection{Joint fit of the static model and Kerr control}

To see whether a single mass can account for both the timing and dynamical data, we minimize the penalized deviance
\begin{equation}
D=\chi^2_{\rm QPO}+\left(\frac{m-m_0}{\sigma_m}\right)^2,
\label{eq:deviance}
\end{equation}
where $m_0$ and $\sigma_m$ are the mass and width in Table~\ref{tab:data}. We report the frequency and mass contributions separately. The optimum lies on the boundary $q=0$, so we avoid assigning a nominal chi-square probability to $D_{\min}$.

\begin{table}[t]
\caption{Joint fits of the static model at its minimum $q=0$. The signed mass residual is $\delta_m=(m_{\rm fit}-m_0)/\sigma_m$. The last two columns give the Kerr spin and radius that reproduce the central frequencies at $m=m_0$. These are fixed-mass solutions.}
\label{tab:fit}
\begin{ruledtabular}
\begin{tabular}{lcccccccc}
Source & $m_{\rm fit}$ & $\nu_U^{\rm fit}$ [Hz] & $\nu_L^{\rm fit}$ [Hz] & $\chi^2_{\rm QPO}$ & $\delta_m$ & $D_{\min}$ & $a_*^{\rm Kerr}$ & $x^{\rm Kerr}$ \\
\hline
XTE J1550--564 & 6.879 & 273.68 & 187.91 & 1.21 & -3.64 & 14.47 & 0.375 & 5.383 \\
GRO J1655--40 & 4.256 & 440.15 & 300.09 & 0.45 & -3.81 & 15.00 & 0.307 & 5.602 \\
GRS 1915+105 & 11.050 & 167.96 & 113.08 & 0.00 & -0.08 & 0.01 & 0.020 & 6.651 \\
\end{tabular}
\end{ruledtabular}
\end{table}

For XTE J1550--564 and GRO J1655--40 the frequency residuals contribute only $1.21$ and $0.45$ to $D_{\min}$ (Table~\ref{tab:fit}). The fitted masses, however, lie $3.64$ and $3.81$ Gaussian widths below the respective dynamical estimates. The corresponding mass terms dominate $D_{\min}=14.47$ and $15.00$. Since increasing $q$ lowers the required mass further, the same discrepancy explains the large odds updates in Table~\ref{tab:mcmc}. For GRS 1915+105 the mass residual is small, although the identification of the peaks is less secure.

We can test the effect of rotation without introducing a quantum correction. For prograde equatorial orbits in Kerr,
\begin{equation}
M\Omega_\phi=\frac{1}{x^{3/2}+a_*},\qquad
\frac{\Omega_r^2}{\Omega_\phi^2}=1-\frac{6}{x}+\frac{8a_*}{x^{3/2}}-\frac{3a_*^2}{x^2},
\label{eq:kerr_control}
\end{equation}
where $a_*=a/M$. Fixing $m=m_0$ leaves two unknowns, $a_*$ and $x$, for the two measured frequencies. The solutions in Table~\ref{tab:fit} lie on stable orbits. For XTE J1550--564 and GRO J1655--40 the required spins are $0.375$ and $0.307$, respectively. These values are comparable to the RP estimates of $0.34\pm0.01$~\cite{Motta2014XTE} and $0.290\pm0.003$~\cite{Motta2014} obtained with additional low-frequency timing information. Our fixed-mass exercise shows that moderate prograde spin alone can reconcile the central frequencies and masses. A comparison integrated over the mass and spin priors follows below.

\clearpage
\clearpage

\subsection{Effect of spin on the static limits}\label{sec:spin}

We use two phenomenological prescriptions for equatorial rotation. The first adapts the modified Newman--Janis construction applied to the earlier EQG black holes~\cite{Ban2025,AzregAinou2014}. Both assume equatorial reflection symmetry and share the static and Kerr limits. Neither follows from a solution of the rotating effective constraint.

In both cases $a=a_*M$ and $g_{tt}=-f$. In the Newman--Janis prescription (NJ) we set the equatorial conformal factor of Ref.~\cite{AzregAinou2014} to $r^2$, giving
\begin{equation}
g_{t\phi}=-a\left(\frac{1}{\sqrt\mu}-f\right),\qquad
g_{\phi\phi}=r^2+a^2\left(\frac{2}{\sqrt\mu}-f\right),\qquad
g_{rr}=\frac{r^2}{\mu f r^2+a^2}.
\label{eq:nj}
\end{equation}
In the second prescription (KR) we retain the Kerr rotation terms and use the same $g_{rr}$ as in NJ,
\begin{equation}
g_{t\phi}=-\frac{2Ma}{r},\qquad
g_{\phi\phi}=r^2+a^2\left(1+\frac{2M}{r}\right),\qquad
g_{rr}=\frac{r^2}{\mu f r^2+a^2}.
\label{eq:kr}
\end{equation}
Both prescriptions give the static EQG metric at $a=0$ and equatorial Kerr at $\zeta=0$. They differ in how the quantum correction enters $g_{t\phi}$ and $g_{\phi\phi}$. For a prograde circular geodesic the frequencies are
\begin{equation}
\Omega_\phi=\frac{-g_{t\phi}'+\sqrt{g_{t\phi}'^2-g_{tt}'g_{\phi\phi}'}}{g_{\phi\phi}'},\qquad
\Omega_r^2=-\frac{1}{2g_{rr}(u^t)^2}\,\frac{\partial^2}{\partial r^2}\!\left(\frac{\E^2g_{\phi\phi}+2\E\Lz g_{t\phi}+\Lz^2g_{tt}}{g_{t\phi}^2-g_{tt}g_{\phi\phi}}\right),
\label{eq:rotfreq}
\end{equation}
where the radial derivative is taken at fixed $\E$ and $\Lz$. We evaluate it before substituting $\E=-(g_{tt}+g_{t\phi}\Omega_\phi)u^t$ and $\Lz=(g_{t\phi}+g_{\phi\phi}\Omega_\phi)u^t$. For $\zeta=0$ Eq.~(\ref{eq:rotfreq}) recovers Eq.~(\ref{eq:kerr_control}).

To locate the ISCO we follow the stable prograde orbits inwards from $x=15$. We define
\[
  \mathcal{N}=(u^t)^{-2}=-(g_{tt}+2g_{t\phi}\Omega_\phi+g_{\phi\phi}\Omega_\phi^2),
  \qquad \Delta_t=g_{t\phi}^2-g_{tt}g_{\phi\phi},\qquad R=(M\Omega_r)^2 .
\]
We refine local minima of $R$ to resolve narrow unstable intervals and accept the first zero of $R$ only if $\mathcal{N}>0$, $g^{rr}>0$, $\Delta_t>0$ and $\Omega_\phi>0$. In particular, a zero of $\mathcal{N}$ marks the end of the timelike sequence even if the limiting value of $R$ is positive. Vertical stability requires information beyond the equatorial plane.

\begin{figure}[t]
\includegraphics[width=\textwidth]{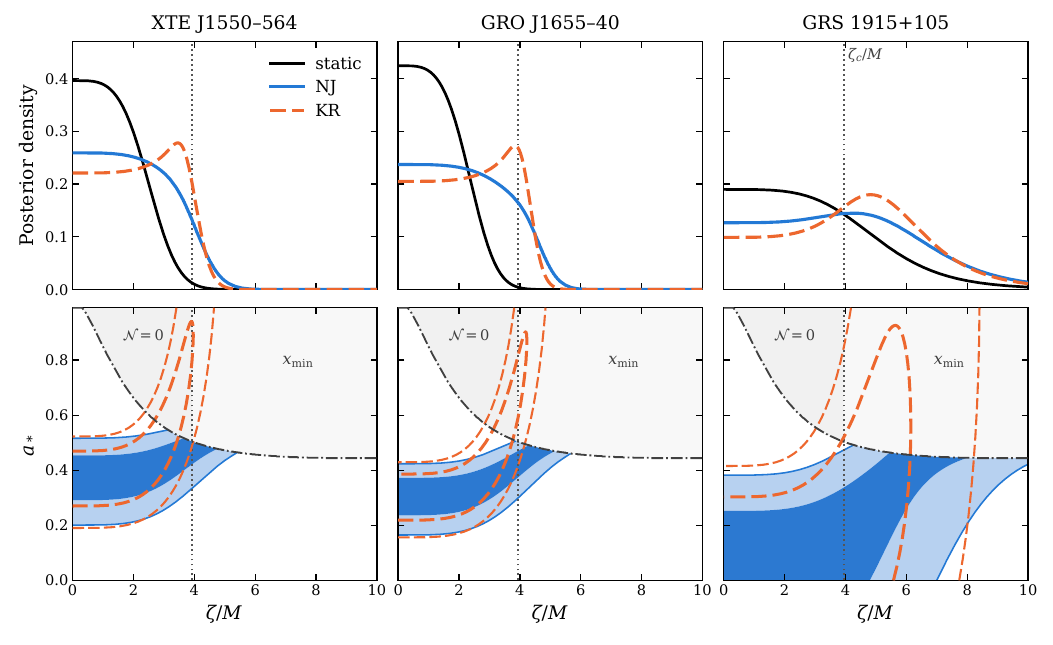}
\caption{Marginal posterior density of $q=\zeta/M$ (upper row) and 68\% and 95\% highest posterior density regions in $(q,a_*)$ (lower row). Black curves give the static result, blue curves and shading denote NJ, and dashed orange curves denote KR. Above the dash-dotted boundary, NJ orbits encounter either a null limit ($\mathcal{N}=0$) or the minimum radius ($x_{\min}$) before reaching a timelike ISCO. The grey regions are excluded only in NJ. The vertical dotted line marks the static transition $q_c$ for reference.}
\label{fig:spin}
\end{figure}

The distinction matters in NJ. At $q=2$ and $a_*=0.8$, the outer sequence becomes null at $x=2.046427$ while $R$ tends to $2.7594$. The algebraic continuation of $R$ has a zero at $x=2.020187$, where $\mathcal{N}=-0.1517$. A massive particle cannot follow this orbit. Elsewhere in the NJ parameter space the stable sequence can extend all the way to $x_{\min}=(2q^2)^{1/3}$ without a marginal orbit. The lower panels of Fig.~\ref{fig:spin} distinguish these two cases.

We start with uniform density on $0\leq q\leq10$, $0\leq a_*\leq0.99$. Let $A$ be the part of this rectangle in which the exterior sequence has a timelike ISCO, and let $F$ be its fractional area. Our baseline rotation model conditions the joint prior on $A$ and uses
\[
  p(q,a_*\mid A)=\frac{\mathbf{1}_A(q,a_*)}{10\times0.99\times F},\qquad
  p(x\mid q,a_*,A)=\frac{\mathbf{1}_{(x_{\rm ISCO},15]}(x)}{15-x_{\rm ISCO}(q,a_*)}.
\]
In KR the entire rectangle is admissible. In NJ we find $F\simeq0.5616$. The outer timelike sequence ends at a null orbit over $11.17\%$ of the rectangle and reaches the minimum radius over $32.67\%$. These fractions describe the prior domain before using any timing data. The marginal NJ prior for $q$ has a 95th percentile of $9.37$, compared with $9.50$ for a uniform prior on $q$.

For each source we calculate the evidence $Z=\int\mathcal{L}_{\rm QPO}\,p\,d\bm\theta$ with the normalized prior of each model. The Kerr comparison fixes $q=0$ and uses the same spin range, mass prior and conditional radial prescription. If $Z_{\rm cut}$ denotes the integral over $A$ with the original rectangular density, then $Z_{\rm NJ}=Z_{\rm cut}/F$. This constant cancels from the normalized NJ posterior but remains in evidence ratios between models.

We use $800\times792$ cells in $(q,a_*)$ for NJ and $800\times396$ for KR, with 910 radial midpoints and 20 mass nodes. Kerr uses 2000 spin and 1600 radial midpoints with 26 mass nodes. Reducing both NJ and KR grids to $400\times198$ cells, 580 radii and 16 mass nodes changes $q_{95}$ by less than $0.008$. A Monte Carlo check with $3\times10^8$ trial pairs $(q,a_*)$ per prescription reproduces all six limits to within $0.011$. For each admissible pair we draw $m$ and $x$ from their priors and weight the sample by its likelihood.

\clearpage
\begin{table}[t]
\caption{Effect of spin on the RP fits. Quadrature gives the medians and equal-tailed 68\% intervals, the 95th percentiles of $q$ and $\zeta$, and the evidence relative to Kerr for each source. NJ and KR denote Eqs.~(\ref{eq:nj}) and~(\ref{eq:kr}). The NJ prior is uniform over the region admitting a timelike ISCO. The static rows provide the quadrature check of Table~\ref{tab:mcmc}.}
\label{tab:spin}
\begin{ruledtabular}
\begin{tabular}{llcccccc}
Source & Model & $M/M_\odot$ & $a_*$ & $r/M$ & $q_{95}$ & $\zeta_{95}$ [km] & $Z/Z_{\rm Kerr}$ \\
\hline
XTE J1550--564 & Static & $6.83^{+0.18}_{-0.19}$ & 0 (fixed) & $6.68^{+0.10}_{-0.09}$ & 2.98 & 29 & $8.64\times10^{-4}$ \\
& NJ & $8.96^{+0.61}_{-0.61}$ & $0.39^{+0.07}_{-0.09}$ & $5.45^{+0.29}_{-0.26}$ & 4.14 & 53 & 0.687 \\
& KR & $8.97^{+0.61}_{-0.61}$ & $0.44^{+0.25}_{-0.11}$ & $5.43^{+0.29}_{-0.26}$ & 4.07 & 52 & 0.453 \\
GRO J1655--40 & Static & $4.24^{+0.06}_{-0.06}$ & 0 (fixed) & $6.69^{+0.06}_{-0.05}$ & 2.76 & 17 & $7.63\times10^{-4}$ \\
& NJ & $5.35^{+0.30}_{-0.30}$ & $0.33^{+0.08}_{-0.08}$ & $5.64^{+0.24}_{-0.22}$ & 4.48 & 35 & 0.751 \\
& KR & $5.35^{+0.30}_{-0.30}$ & $0.37^{+0.29}_{-0.10}$ & $5.63^{+0.25}_{-0.22}$ & 4.31 & 33 & 0.488 \\
GRS 1915+105 & Static & $10.60^{+0.64}_{-1.14}$ & 0 (fixed) & $6.90^{+0.59}_{-0.23}$ & 6.77 & 83 & 1.899 \\
& NJ & $11.37^{+1.49}_{-1.66}$ & $0.20^{+0.16}_{-0.13}$ & $6.57^{+0.78}_{-0.56}$ & 8.06 & 108 & 1.406 \\
& KR & $11.19^{+1.56}_{-1.84}$ & $0.28^{+0.39}_{-0.19}$ & $6.63^{+0.89}_{-0.59}$ & 7.93 & 98 & 1.011 \\
\end{tabular}
\end{ruledtabular}
\end{table}

With spin free, the NJ median masses for XTE J1550--564 and GRO J1655--40 are $8.96M_\odot$ and $5.35M_\odot$, consistent with the dynamical estimates (Table~\ref{tab:spin}). The KR values differ by at most $0.01M_\odot$. Relative to the static model, the evidence increases by factors of $794$ and $984$ in NJ, $524$ and $640$ in KR, and $1157$ and $1311$ in Kerr. The data favor rotation, with Kerr giving the largest evidence for both sources under the stated priors.

In the upper panels of Fig.~\ref{fig:spin}, $q_{95}$ for XTE J1550--564 rises from $\XTEqUpper$ to $4.14$ in NJ and $4.07$ in KR. For GRO J1655--40 it rises from $\GROqUpper$ to $4.48$ and $4.31$. All four limits exceed the static threshold $q_c$. The equatorial metrics alone do not determine the global horizon structure, so we assign no branch probabilities to the rotating fits.

\pagebreak[4]
The lower panels of Fig.~\ref{fig:spin} show how prograde spin offsets the effect of increasing $q$. At fixed central mass the two frequencies select a curve in $(q,a_*,x)$. At $q_c$, XTE J1550--564 requires $a_*=0.48$ in NJ or $0.95$ in KR. For GRO J1655--40 the values are $0.42$ and $0.72$. The NJ curves leave the allowed domain at $q\simeq4.23$ and $4.73$, respectively. The KR curves reach the spin ceiling at $q\simeq3.98$ and $4.29$.

Keeping $q$ uniform in NJ and normalizing the allowed spin interval separately at each $q$ gives $q_{95}=4.29$, $4.62$ and $8.31$ in the source order of Table~\ref{tab:spin}. We also test a prior over the full rectangle. Where the ISCO is absent, the radial interval then starts just outside the null orbit or the minimum radius, whichever ends the outer stable sequence. The limits rise to $5.73$, $6.01$ and $8.71$. In KR, restricting the spin to $a_*\leq0.7$ gives $3.66$, $3.91$ and $7.64$.

For GRS 1915+105 the baseline limits of $8.06$ and $7.93$ are close to the respective prior percentiles of $9.37$ and $9.50$. The median spins of $0.20$ and $0.28$ also lie below the continuum-fitting estimates. An early analysis gave $a_*>0.98$~\cite{McClintock2006}, while revised system parameters allow a wider range of approximately $0.4$--$0.99$~\cite{Mills2021}. Given the broad spin posteriors and the uncertain pairing of the peaks, we draw no firm conclusion about this source's geometry.

Static shadow bounds of $q\lesssim5.49$ for M87* and $q\lesssim1.88$ (VLTI) or $3.04$ (Keck) for Sgr~A*~\cite{Paul2026} correspond to much larger lengths than those in Table~\ref{tab:spin}, since $\zeta=qM$. A universal limit on $\zeta$ or on the transition mass $m_o$ would require fitting a common dimensional parameter across sources.

A third simultaneous frequency could reduce the spin degeneracy. The two high-frequency peaks in GRO J1655--40 were accompanied by a QPO near $17.3$\,Hz~\cite{Motta2014}. Its RP interpretation as nodal precession, $\nu_\phi-\nu_\theta$, requires derivatives of the metric away from the equatorial plane, which Eqs.~(\ref{eq:nj}) and~(\ref{eq:kr}) leave unspecified.

\subsection{Mass--quantum-parameter degeneracy in M82 X-1}\label{sec:m82}

\begin{figure}[!hb]
\includegraphics[width=0.65\textwidth]{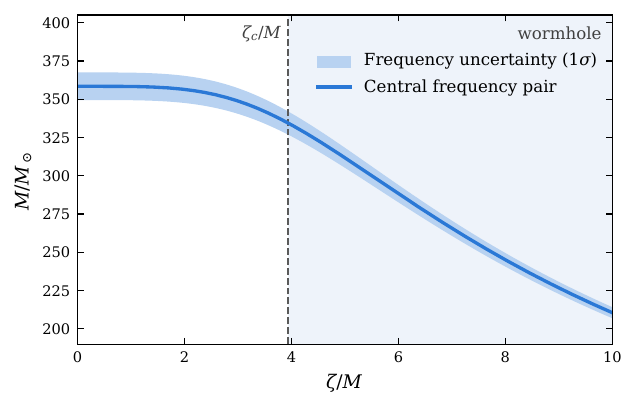}
\caption{Mass required to reproduce the M82 X-1 frequency pair in the static RP model. The band shows one standard deviation from linear propagation of the independent frequency errors. The dashed line marks $q_c$ and the shaded region the wormhole branch. No mass prior enters this curve.}
\label{fig:m82}
\end{figure}

Without an independent mass prior, the two frequencies of M82 X-1 determine a curve in the static model. At each $q$ we first solve for the stable radius $x(q)$ and then obtain the mass from the upper frequency,
\begin{equation}
\frac{\Omega_r(x,q)}{\Omega_\phi(x,q)}=1-\frac{\nu_L}{\nu_U},\qquad
m(q)=\frac{32\,310\,{\rm Hz}}{\nu_U}\,[M\Omega_\phi(x(q),q)].
\label{eq:m82_curve}
\end{equation}
Figure~\ref{fig:m82} gives masses of about $\MzeroMightyTwo M_\odot$ at $q=0$, $\McriticalMightyTwo M_\odot$ at $q_c$ and $\MeightMightyTwo M_\odot$ at $q=8$. Adjusting the mass and radius together reproduces the observed pair on either branch. The frequencies alone place no upper bound on $q$ over the range shown.

\clearpage
\section{Conclusions}\label{sec:conclusions}

The static relativistic precession model reproduces both high-frequency QPOs of GRO J1655--40 within their quoted uncertainties. The difficulty lies in the mass required to do so. The best fit gives $4.26M_\odot$, well below the dynamical estimate of $(5.4\pm0.3)M_\odot$. We find a similar discrepancy in XTE J1550--564, where the fitted mass is $6.88M_\odot$ compared with $(9.1\pm0.61)M_\odot$. These are also the two sources that place the tightest bounds on the quantum length in our static analysis.

To understand why, it helps to consider what each observation tells us. At fixed $q=\zeta/M$, the ratio of the peak frequencies selects an orbital radius in units of the mass. The upper frequency then fixes the mass itself. Increasing $q$ moves the selected orbit outwards, so matching the same upper frequency requires a smaller mass. For both sources, this shift widens a discrepancy already present in the Schwarzschild limit. This explains why the static fits strongly favor the black-hole branch even though they account poorly for the mass measurements. The 95\% upper limits on $q$ are $\XTEqUpper$ for XTE J1550--564 and $\GROqUpper$ for GRO J1655--40, both below the static transition at $q_c\simeq3.94$.

The exterior orbits themselves give little indication of where the transition occurs. The photon sphere, the ISCO and the radii selected by the QPO frequency ratios all vary smoothly across $q_c$. The lapse alone determines where the radial epicyclic frequency vanishes and thus fixes the ISCO. Outside the ISCO, the radial metric factor also affects the frequency of small radial oscillations and hence the rate of periastron precession. At the critical horizon, the vanishing factor $\sqrt{\mu}$ compensates for the divergent derivative of the lapse. The Hawking temperature therefore remains finite and nonzero as the horizon reaches the minimum areal radius. Along a sequence of black holes with fixed $\zeta$, the heat capacity remains negative and the first law is consistent with the Bekenstein--Hawking area law.

Moderate prograde spin brings the timing and dynamical mass estimates into agreement for XTE J1550--564 and GRO J1655--40. Kerr gives the highest Bayesian evidence for both sources under the adopted priors. In the two phenomenological rotating extensions, the 95\% upper limits on $q$ rise to $4.07$--$4.14$ for XTE J1550--564 and $4.31$--$4.48$ for GRO J1655--40. The choice of the inner orbital boundary also matters. In the Newman--Janis prescription, for example, the limit for GRO J1655--40 increases from $4.48$ to $6.01$ when we include stable orbital sequences that end at a null orbit or at the minimum radius. All of these upper limits exceed $q_c$. Since the rotating metrics describe only the equatorial plane, we cannot use the static threshold to decide whether a rotating solution has a horizon.

For GRS 1915+105 the fitted mass agrees well with the dynamical estimate, but the peaks near $113$ and $168$\,Hz have yet to be established as a simultaneous pair. Allowing them to originate at different radii changes the upper bound on $q$ only modestly. The result is more sensitive to the uncertainty assigned to the mass. For M82 X-1, the commonly quoted mass estimate already uses the QPOs. The same frequency pair can be reproduced on either static branch by adjusting the mass and emission radius together. An independent mass measurement would help locate the source along the curve in Fig.~\ref{fig:m82}. The length scales probed by these observations remain far above the Planck scale.

The simultaneous detection of three QPOs in GRO J1655--40 offers a way to test the role of spin more directly. If the low-frequency peak arises from nodal precession at the same radius as the two high-frequency peaks, it carries information about motion out of the orbital plane. Predicting this frequency requires a metric specified away from the equatorial plane, ideally one derived from the effective gravitational constraint. With such a metric, we could test whether the spin and quantum length inferred from the high-frequency pair also reproduce the observed low-frequency peak.

\section*{Data availability}
The QPO frequencies and mass estimates used in this work are listed with their sources in Table~\ref{tab:data}. The model equations, priors and numerical integration settings are given in Secs.~\ref{sec:freq}--\ref{sec:mcmc}. No new observations were made.

\linespread{0.97}\selectfont
\bibliography{refs}

\end{document}